\documentclass[12pt]{article}   
\usepackage{fullpage}
\usepackage[super,sort,comma]{natbib}

\usepackage{amssymb}
\usepackage{amsmath}
\usepackage{hyperref}
\usepackage{algorithm}
\usepackage{algpseudocode}
\usepackage{subfig}
\usepackage{xcolor}
\usepackage{authblk}
\usepackage{graphicx}

\begin{document}
\newcommand{\Rp}{\mathbb{R}_{\geq 0}}
\newcommand{\Rpp}{\mathbb{R}_{+}}
\newcommand{\pluseq}{\mathrel{+}=}
\newcommand{\asteq}{\mathrel{*}=}

\title{TorchBeam: Cone Beam CT projection simulation in PyTorch} 

\author[1,2]{Nikita Moriakov} 
\author[2]{Efstratios Gavves}
\author[3]{Jonathan H. Mason}
\author[1]{Carmen Seller-Oria}
\author[1]{Jonas Teuwen} 
\author[1]{Jan-Jakob Sonke}

\affil[1]{Netherlands Cancer Institute, Plesmanlaan 121, Amsterdam 1066 CX, the Netherlands}
\affil[2]{University of Amsterdam, Science Park 900, Amsterdam 1098 XH, the Netherlands}
\affil[3]{Elekta Limited, Cornerstone, Crawley, UK}

\maketitle

\begin{abstract}
Cone Beam CT (CBCT) is an important imaging modality nowadays, however lower image quality of CBCT compared to more conventional Computed Tomography (CT) remains a limiting factor in CBCT applications. Deep learning reconstruction methods are a promising alternative to classical analytical and iterative reconstruction methods, but applying such methods to CBCT is challenging due to the lack of ground truth data needed for supervised training. In this preprint, we document our CBCT projection simulator framework, which we employ for the development of deep learning-based CBCT reconstruction algorithms. The core component of the framework is a fast CBCT scatter simulator supporting an arbitrary per-voxel water-bone material mix, which relies on quasi-Monte Carlo method for scatter estimation. The simulator is implemented as a PyTorch CUDA extension and has been tested against Geant4.
\end{abstract}

\section{Elementary X-ray photon physics}
\label{ss.physics}

A photon travelling through human tissues at typical X-ray energies in the $20-120$ kEv range can either pass through unhindered, or undergo one of the following most common interactions:
\begin{enumerate}
\item photoelectric absorbtion, where the photon is absorbed and an electron is ejected;
\item Compton scattering, where the photon collides with an electron, causing the electron to recoil and a scattered photon with lower energy to be emitted;
\item Rayleigh scattering, where the photon interacts with the whole atom, and a scattered photon with the same energy is emitted.
\end{enumerate}
Occurence of any of these interactions, as well as the direction of scattered photon in case of Compton and Rayleigh interactions, is probabilistic in nature and depends on the atomic composition of the material and the photon energy. For the purposes of this paper we assume that patients are composed from water and bone materials, i.e., each voxel is a mix of bone and water densities. To specify this decomposition, we will use dimensionless relative densities $\rho^w(x)$ and $\rho^b(x)$ which measure the density of material $m \in \{ w, b\}$ present in a voxel $x$ relative to the density of material $m$ under normal conditions.

Firstly, consider a photon $\gamma$ with energy $e>0$ traveling from its initial position $x \in \mathbb R^3$ in the direction of unit vector $\vec v \in S^2$, $S^2:=\{\vec v \in \mathbb R^3: \| \vec v\| = 1\}$. Then, according to Beer-Lambert law, the probability $p_0(x, \vec v, e)$ that the photon escapes the patient is given by
\begin{equation}
\label{eq.beer}
p_0(x, \vec v, e) := \exp\left( - \int_0^{\infty} \mu_{\text{tot}, e}(x + t \vec v) \mathrm d t\right).
\end{equation}
Here, $\mu_{\text{tot}, e}(\cdot): \Omega_X \to \Rp$ is a function specifying \emph{total attenuation coefficient}, measured in $\mathrm{mm}^{-1}$ in this paper, at a given energy level $e > 0$, measured in keV, in the spatial domain $\Omega_X \subset \mathbb R^3$ occupied by the patient.  A photon which passes through the patient unhindered and which is recorded by the X-ray detector is called a \emph{primary} photon. More generally, Beer-Lambert law implies that
\begin{align*}
  &\mathbb P(\gamma \text{ travels distance} > s| x, \vec v, e) = \\
  &=\exp\left( - \int_0^s \mu_{\text{tot}, e}(x + t \vec v) \mathrm d t\right), 
\end{align*}
therefore, for $s \geq 0$
\begin{align}
\label{eq.lambdameas}
  &\lambda (s | x, \vec v, e):=\mathbb P(\gamma \text{ interacts in } [0, s]| x, \vec v, e) = \nonumber \\
  &= 1 - \exp\left( - \int_0^s \mu_{\text{tot}, e}(x + t \vec v) \mathrm d t\right). 
\end{align}
Under reasonable assumptions about $\mu_{\text{tot}, e}$, $\lambda$ is continuous, non-decreasing and can be used to define integrals w.r.t. photon travel distance as Lebesgue-Stieltjes integrals $\int f(s) d \lambda(s|x, \vec v, e)$ \cite{halmos1974}. In order to conditionally sample interaction distance $u \sim \lambda$ via inverse transform method it suffices to sample a uniform random variable $\overline u \sim \mathcal U(0,1)$ and solve the equation
\begin{equation}
\label{eq.distsample}
\lambda (u | x, \vec v, e) = (1 - p_0(x, \vec v, e)) \overline u \quad \text{for } u>0,
\end{equation}
in this case we write $u \sim_{\overline u} \lambda$. For $u \sim \lambda$, a single-sample Monte Carlo estimate of an integral $\int f(s) d \lambda(s|x, \vec v, e)$ with respect to the travel distance is given by
\begin{equation}
\label{eq.mcdist}
\int f(s) d \lambda(s|x, \vec v, e) \approx (1 - p_0(x, \vec v, e)) f(u).
\end{equation}

Secondly, given a water-bone decomposition, total attenuation can be decomposed as $\mu_{\text{tot}, e} = \mu_{\text{tot}, e}^w + \mu_{\text{tot}, e}^b$ for the corresponding water and bone attenuation components, where $ \mu_{\text{tot}, e}^w, \mu_{\text{tot}, e}^b: \Omega_X \to \Rp$. For $m \in \{ w, b\}$ and $x \in \mathbb R^3$, $\mu_{\text{tot}, e}^{m}(x) = \rho^{m}(x) \overline \mu_{\text{tot}, e}^{m}$ where $\overline \mu_{\text{tot}, e}^{m} \in \Rp$ is the total attenuation of $m$ at energy $e>0$ under normal temperature and pressure conditions. If the photon undergoes an interaction at a point $x$ along its path, the conditional probability that it has interacted with material $m \in \{w, b\}$ is given by 
\begin{equation}
  \mathbb P(\text{interaction with } m| \gamma \text{ interacted at } x) = \frac{\mu_{\text{tot}, e}^m(x)}{\mu_{\text{tot}, e}(x)}.
\end{equation}
These considerations will allow to reduce sampling scattered photon paths for a mix of materials to a hierarchical sampling procedure wherein interacting material is sampled from a Bernoulli distribution first, so in the remainder of the section we focus on modeling a single material and omit it in the notation.

Thirdly, if a photon has interacted at a point $x$, the conditional probabilities for each specific interaction type can be determined, since the total attenuation coefficient $\mu_{\text{tot}, e}$ for a particular material is composed from the corresponding photoelectric (p), Compton (c) and Rayleigh (r) attenuation components:
\begin{equation}
\mu_{\text{tot}, e} = \mu_{\text{p}, e} + \mu_{\text{c}, e} + \mu_{\text{r}, e},
\end{equation}
where $\mu_{\text{p}, e}, \mu_{\text{c}, e}, \mu_{\text{r}, e}: \Omega_X \to \Rp$. Then the conditional probability that a specific interaction $\text{T} \in \{p, c, r\}$ took place can be computed as
\begin{equation}
  \mathbb P(\text{interaction type T}| \gamma \text{ interacted at } x) = \frac{\mu_{\text{T}, e}(x)}{\mu_{\text{tot}, e}(x)}.
\end{equation}
The relative frequencies of photoelectric, Compton and Rayleigh events depend on the photon energy and the atomic composition of the material, and in practice this \emph{cross-section} data is available for many standard materials such as water and cortical bone in specialized databases. We rely on the xraylib library \cite{xraylib2011} to access this information.

Finally, to specify scatter distribution, it is necessary to define a conditional measure $\nu(\cdot |x, \vec v, e)$ on $S^2 \times \Rpp$ which determines scattering direction and energy of photon which has interacted at a point $x$ with initial direction $\vec v$ and energy $e$. $\nu$ is in general not a probability measure, since $ \nu( S^2 \times \Rpp |x, \vec v, e)$ by definition equals the conditional probability that the photon which has interacted has undergone either Compton or Rayleigh scattering. It is known that the distribution defined by $\nu$ on $S^2$ is invariant w.r.t. rotations along $\vec v$. Additionally, if a photon with energy $e > 0$ undergoes Compton scattering with scatter angle $\theta$ between new and old directions, the energy $e'$ of the scattered photon is reduced and is given by
\begin{equation}
e' = \frac{e}{1 + \frac{e}{m_e c^2} (1 - \cos \theta)}.
\end{equation}
If, on the other hand, a photon undergoes Rayleigh scattering, its energy remains unchanged and $e' = e$. Therefore, the measure $\nu$ can be completely determined from the \emph{differential cross-section} data for the scattering angle $\theta$ for Compton and Rayleigh interactions, which can be accessed via e.g. xraylib library, and the formulas for energy above.

In our simulator, cross-section and differential cross-section data for water and bone has been exported from xraylib and embedded into the source code.

\section{Primary simulation} 
\label{ss.tomo}

In this work we simulate a common clinical acquisition geometry for a  Linac-integrated CBCT scanner from Elekta \cite{letourneau2005} with a medium field-of-view setting and offset detector. The source-isocenter distance is $1000$ mm and the isocenter-detector plane distance is $536$ mm. The detector is offset by approximately $115$ mm to the side in the direction of rotation to give an increased Field of View. Square detector panel with a side of $409.6$ mm and $256 \times 256$ pixel array is used. Photons from the X-ray source pass through the collimator and the bow-tie filter, and the resulting photon distribution is simulated and stored in a \emph{phase file}.

The total photon count emitted from the source is denoted by $I_{\Sigma}$. To speed up the computation, X-ray energy spectrum is discretized in 10 energy bins $\{[10i \text{ keV}, 10(i+1) \text{ keV})\}_{i=2}^{11}$ with centers at energy levels $E=\{ 25 \text{ keV}, 35 \text{ keV}, \dots, 115 \text{ keV}\}$. To account for the nonuniformity of the photon distribution across the detector, for  $e \in E$ the intensity map $I_{0, e}$ is defined by binning photon distribution from the phase file. Therefore $I_{0, e}(\sigma)$ is the unattenuated X-ray photon count for energy bin centered around $e \in E$ arriving at a detector element $\sigma$. To simulate energy-dependent detector readings, detector response function $\mathrm{r}$ is approximated as a piecewise linear function such that $r_{20} = 5, r_{60} = 20, r_{120}=10$, where the values between the key points $20 \text{ keV}, 60 \text{ keV}, 120 \text{ keV}$ are computed with linear interpolation \cite{Poludniowski_2009}.

For both primary and scatter simulation it is necessary to derive an approximate water-bone decomposition from a single-energy CT scan, we adopt the approach of \cite{wang2018}. For notation convenience, Hounsfield values $\mathrm{HU}$ of a CT scan acquired at a known kVp are first converted to modified CT numbers by setting $\hat \rho = 0.001 \cdot \mathrm{HU} + 1$. Next, dimensionless constants $\tau_1 = 1.2, \tau_2 = 1.6, \kappa_b = \frac{\overline \mu_{\text{tot}, 0.55 \cdot \text{kVp}}^w}{\overline \mu_{\text{tot}, 0.55 \cdot \text{kVp}}^b}$ are set. The constant $\kappa_b$ is the kVp-specific ratio between linear attenuations of water and bone at the corresponding effective photon energy. This allows to define water $\rho_w$ and bone $\rho_b$ relative densities as continuous functions of $\hat \rho$ as
\begin{equation}
\rho_w := 
\begin{cases} 
  0 & \hat \rho < \tau_0 \\
  \hat \rho & \tau_0 \leq \hat \rho < \tau_1 \\
  \frac {\tau_1(\tau_2 - \hat \rho)}{\tau_2 - \tau_1} & \tau_1 \leq \hat \rho < \tau_2 \\
  0 & \hat \rho \geq \tau_2 
   \end{cases}
\end{equation}
and
\begin{equation}
\rho_b := 
\begin{cases} 
  0 & \hat \rho < \tau_1 \\
  \kappa_b \frac {\tau_2(\hat \rho - \tau_1)}{\tau_2 - \tau_1} & \tau_1 \leq \hat \rho < \tau_2 \\
  \kappa_b \hat \rho & \hat \rho \geq \tau_2. 
   \end{cases}
 \end{equation}
Therefore, for $m \in \{w, b\}$ and energy $e > 0$ we set $\mu_{\text{tot}, e}^m(x) := \rho_m(x) \overline \mu_{\text{tot}, e}^m$, resulting units being $\mathrm{mm}^{-1}$. The simulator does not impose any restrictions on per-voxel material water-bone mix, i.e., arbitrary $\rho_w \geq 0$ and $\rho_b \geq 0$ are supported as input to the simulator. We will denote the resulting mapping from a CT scan $\mu$ into a collection water-bone attenuations for every energy level by $\widetilde \mu$. 
 
The \textit{cone-beam transform operator}, or simply the \textit{projection operator}, is defined as an integral operator
\begin{equation}
\mathcal P(\mu)(t, u) = \int_{L_{t, u}} \mu(z) \mathrm d z, 
\end{equation}
where $\mu = \mu(\cdot): \Omega_X \to \mathbb R$ and $L_{t, u}$ is a line from the source to the detector element $u$ at time $t$. $\mathcal P$ is a linear operator, and Hermitian\footnote{For suitably defined $L^2$ function spaces.} adjoint $\mathcal P^*$ of $\mathcal P$ is called the \textit{backprojection operator}. Using the projection operator $\mathcal P$ and the water-bone decomposition operation, we approximate noisy polychromatic primary (i.e., non-scattered) component of the corresponding set of CBCT projections as a finite sum 
\begin{align}
  \label{eq.primarymodel}
  \widetilde{\mathcal P}_p(\mu) &:= \sum\limits_{e \in E} \mathrm{r}(e) \cdot \text{\texttt{Poisson}}(I_{0, e}  e^{-\mathcal P (\widetilde \mu_{\text{tot}, e})}) = \nonumber \\ 
  &=\sum\limits_{e \in E} \mathrm{r}(e) \cdot \text{\texttt{Poisson}}(I_{0, e}  e^{-\mathcal P (\widetilde \mu_{\text{tot}, e}^w + \widetilde \mu_{\text{tot}, e}^b)}).
\end{align}
Therefore, $\widetilde{\mathcal P}_p(\mu)$ denotes simulated primary CBCT projection data given the CT scan $\mu$.

\section{Path integral formalism and scatter simulation}
\begin{algorithm}
\centering
\begin{algorithmic}[1]
  \Procedure{\texttt{SamplePath}}{$\mathit{Src}$, $\mu$}
\State $P \gets []$ \Comment{Initialize output list}
\State $S \gets \mathrm{Sobol}_{5n}(N)$ \Comment{Get $N=|\mathit{src}|$ samples of $5n$-dimensional Sobol sequence}
\For{$i \gets 1, \dots, N$}
\State $x, \vec v, e \gets x_0, \mathit{Src}[i][0], \mathit{Src}[i][1]$ \Comment{Get source direction \& energy} 
\State $X, E \gets [x], [e]$ \Comment{Init lists of positions \& energies}
\State $l \sim_{S[i][0]} \lambda(\cdot |x,\vec v,e)$ \Comment{Sample interaction distance}
\State $w \gets 1-p_0(x, \vec v, e)$ \Comment{$\mathbb P (\text{photon doesn't escape})$} 
\State $W \gets [w]$ \Comment{Append weight} 
\State $x \gets x+l \vec v$ \Comment{Compute interaction point}
\State $X \gets X + [x]$ \Comment{Append interaction point}
\State $V \gets [\vec v]$ \Comment{List of direction vectors}
\For{$j \gets 1, \dots, n$}
\State $k \gets 1+5(j-1)$ \Comment{Offset for Sobol sequence}
\State $\mathrm{m} \sim_{S[i][k]} \mathrm{Ber}(\frac{\mu_{\text{tot}^, e}^w(x)}{\mu_{\text{tot}, e}(x)})$ \Comment{Sample material $\mathrm{m} \in \{w, b\}$}
\State $\mathrm{T} \sim_{S[i][k+1]} \mathrm{Ber}(\frac{\mu_{\text{c}, e}^{\mathrm m}(x)}{\mu_{\text{c}, e}^{\mathrm m}(x) + \mu_{\text{r}, e}^{\mathrm m}(x)})$ \Comment{Sample interaction $\mathrm{T} \in \{c, r\}$}
\State $w \gets w \cdot \frac{1-\mu_{\text{p}, e}^{\mathrm m}(x)}{\mu_{\text{tot}, e}^{\mathrm m}(x)}$ \Comment{$\mathbb P ( \mathrm{T} \in \{c, r\} | \text{photon interacts})$}
\State $\vec v, e \sim_{S[i][k+2], S[i][k+3]} \nu_{\mathrm m, \mathrm T}(\cdot |\vec v, e)$ \Comment{Sample direction \& energy}
\State $l \sim_{S[i][k+4]} \lambda(\cdot |x,\vec v,e)$ \Comment{Sample interaction distance}
\State $w \gets w (1-p_0(x, \vec v, e))$ \Comment{$\mathbb P (\text{photon doesn't escape})$}
\State $W \gets [w]$ \Comment{Append weight} 
\State $x \gets x+l \vec v$ \Comment{Compute interaction point}
\State $X \gets X + [x]$ \Comment{Append interaction point}
\State $V \gets V + [\vec v]$ \Comment{Append direction vector}
\State $E \gets E + [e]$ \Comment{Append energy}
\EndFor
\State $P \gets P + [X, V, E, W]$
\EndFor
\State \textbf{return} $P$
\EndProcedure
\end{algorithmic}
\caption{Path sampling}
\label{alg:scatter}
\end{algorithm}

\begin{algorithm}
\centering
\begin{algorithmic}[1]
\Procedure{\texttt{Integrate}}{$P$, $\mu$}
\State $S \gets \mathrm{zeros}(\text{Detector})$ \Comment{Initialize zero scatter estimate}
\State $\vec n \gets \text{DetectorNormal}$ \Comment{Get detector normal}
\For{$[X, V, E, W] \in P$} \Comment{Loop over paths}
\For{$\sigma \in \text{Detector}$} \Comment{Loop over detector elements $\sigma$}
\For{$[x, \vec v, e, w] \in \mathrm{zip}(X, V, E, W)$} \Comment{Loop over inter. points}
\State $\vec v_s \gets \mathrm{normalize}(\sigma_{\text{center}} - x)$ \Comment{Vector to pixel center}
\State $e' \gets \frac{e}{1 + e(1 - \langle \vec v, \vec v_s \rangle)/(m_e c^2)}$ \Comment{Compton scattering energy}
\State $s_c \gets \nu_{w, c} \frac{\mu_{\text{tot}^, e}^w(x)}{\mu_{\text{tot}, e}(x)} + \nu_{b, c} \frac{\mu_{\text{tot}^, e}^b(x)}{\mu_{\text{tot}, e}(x)}$
\State $s_r \gets \nu_{w, r} \frac{\mu_{\text{tot}^, e}^w(x)}{\mu_{\text{tot}, e}(x)} + \nu_{b, r} \frac{\mu_{\text{tot}^, e}^b(x)}{\mu_{\text{tot}, e}(x)}$
\State $s \gets s_c p_0(x, \vec v_s, e') \mathrm{resp}(e') + s_r p_0(x, \vec v_s, e) \mathrm{resp}(e)$
\State $S[\delta] \pluseq \frac{s  w |\langle \vec n, \vec v_s \rangle| \mathrm{area}(\sigma) }{\| \sigma_{\text{center}} - x\|_2^2}$ \Comment{Approximate $\int\limits_{\mathrm{proj}_{x}(\sigma)}$}
\EndFor
\EndFor
\EndFor
\State \textbf{return} $S$
\EndProcedure
\end{algorithmic}
\caption{Path integration}
\label{alg:scatter2}
\end{algorithm}

\label{ss.path}
Given the elementary introduction to X-ray physics in \ref{ss.physics}, we now briefly describe our approach to scatter simulation, which is based on \cite{lin21}. To simplify the notation we assume that the X-ray source and the detector are fixed. On a high level, the scatter signal $y_{\infty}(\sigma)$ recorded at a detector pixel $\sigma$ is expressed as an integral over the space of possible photon paths. Similarly, for $n \in \mathbb N$ we let $y_n(\sigma)$ denote the scatter contribution from photons that have undergone exactly $n$ Compton or Rayleigh interactions. Then $y_{\infty} = \sum\limits_{n > 0} y_n$, but in practice it suffices to truncate this sum due to rapidly decreasing contribution from higher-order events.

Let $\mathbb R_+^n$ be the set of all non-increasing $n$-tuples of positive numbers. The finite-order \emph{scatter path space} is defined for $n \in \mathbb N$ as
\begin{equation}
  \Pi^n = \{\overline{ x_0x_1 \dots x_n x_{n+1} } : |x_ix_{i+1}| = l_i > 0 \ \forall i\} \times \mathbb R_+^{n+1}
\end{equation}
and the infinite-order scatter path space is defined as $\Pi^{\infty} = \cup_{n>0} \Pi^n$. The element $(\mathbf x, \mathbf e) \in \Pi^n$ describes a possible scattered photon path where $x_1,\dots,x_n$ are scattering points and $e_0, \dots, e_{n}$ are photon energies. Scattered paths form a subset of all possible photon paths, which carries a probability measure $\Xi$ expressing the probability of each photon path starting from the X-ray source with known initial distribution. Then the expected scatter signal contribution for the detector element $\sigma$ is formally given by
\begin{equation}
\label{eq.pointsample}
y_{\infty}(\sigma) = I_{\Sigma} \int_{\Pi^{\infty}} \mathbb I(\mathbf x \text{ ends in } \sigma) \mathrm{r}(\text{last } e\in \mathbf e) \mathrm d \Xi (\mathbf x, \mathbf e). 
\end{equation}
Similar equation holds for $y_n$ with $\Pi^{\infty}$ replaced by $\Pi^n$. To compute $y_n$, we express this integral as
\begin{align}
\label{eq.pathint}
  &y_n(\sigma)= \nonumber \\
  &I_{\Sigma}\int\limits_{S^2 \times \Rpp} \mathrm d \nu_0 (\vec v_0, e_0) \int\limits_{\Rpp} \mathrm d \lambda (l_1 | x_0, \vec v_0, e_0) \nonumber \\
  &\cdot \int\limits_{S^2 \times \Rpp} \mathrm d \nu(\vec v_1, e_1|x_1, \vec v_0, e_0)  \int\limits_{\Rpp} \mathrm d \lambda (l_2 | x_1, \vec v_1, e_1) \nonumber  \\
  &\cdot \int\limits_{S^2 \times \Rpp} \mathrm d \nu(\vec v_2, e_2|x_2, \vec v_1, e_1) \cdots \int\limits_{\Rpp} \mathrm d \lambda (l_n | x_{n-1}, \vec v_{n-1}, e_{n-1}) \nonumber \\
  &\cdot \int\limits_{\mathrm{pr}_{x_n}(\sigma) \times \Rpp}  p_0(x_n, \vec v_n, e_n)  \mathrm{r}(e_n) \mathrm d \nu(\vec v_n, e_n|x_n, \vec v_{n-1}, e_{n-1}).
\end{align}
In the integral above, $\nu_0$ is a probability measure on $S^2 \times \Rpp$ determining the source photon distribution derived from the phase file. Next, for a photon $\gamma$ with starting position $x \in \mathbb R^3$, a direction vector $\vec v \in S^2$ and energy $e \in \Rpp$ the measure $\lambda (\cdot | x, \vec v, e )$ specifies photon travel distance distribution defined in \eqref{eq.lambdameas}. To specify direction and energy of a scattered photon, we use the measure $\nu(\cdot |x, \vec v, e)$ on $S^2 \times \Rpp$derived from differential cross-section data. Finally, $\mathrm{pr}_{x}(\sigma) \subset S^2$ denotes the central projection of a detector element $\sigma$ onto the unit sphere with center $x$, i.e., $\mathrm{pr}_{x}(\sigma) := \{ \vec v \in S^2: (x + \Rpp \cdot \vec v) \cap \sigma \neq \varnothing\}$, and $p_0(x_n, \vec v_n, e_n)$ denotes the probability that $\gamma$ escapes the patient defined in \eqref{eq.beer}.

For computational reasons, the integral in \eqref{eq.pathint} cannot be evaluated with quadrature rules alone, making quasi-Monte Carlo methods relevant. In our approach we first rely on quasi-Monte Carlo to sample variables in this integral up to $l_n$ to generate paths $(\mathbf x^1, \mathbf e^1), \dots, (\mathbf x^N, \mathbf e^N) \in \Pi^{n-1}$ for the Compton/Rayleigh events up to order $n$ which are stored in GPU memory. Then, for each $i=1,\dots,n$ and $j=1,\dots, N$ expected scatter contribution from the $i$-th interaction point $x_i^j \in \mathbf x^j$ of $j$-th path for each detector element $\sigma$ is explicitly aggregated. Compared to \cite{lin21}, we explicitly support multiple materials in a single voxel and split scatter simulation into sampling step and integration step. Since both steps are highly parallelizable, this allows for an efficient CUDA implementation.

The path sampling step is presented in Alg. \ref{alg:scatter}, and the integration step is presented in Alg. \ref{alg:scatter2}. We start with a small set of source photons $\mathit{Src}$, for which we compute expected total scatter signal. An important distinction from classical Monte Carlo is the use of Sobol sequences instead of i.i.d. uniform pseudo-random numbers to sample photon paths in Lines 7, 15, 16, 18, 19 of Alg. \ref{alg:scatter}. In particular, in Lines 15-16 material and interaction are sampled types from the corresponding Bernoulli distributions, in Lines 7 and 19 interaction distances are sampled and in Line 18 scattered photon direction is sampled (which determines scattered photon energy as well). Since we only use $|\mathit{Src}|$ photons from the entire phase file, the output of $\mathrm{Int}$ should be scaled by $\frac {I_{\Sigma}}{|\mathit{Src}|}$ to produce total scatter estimate with correct intensity. Therefore, complete scatter simulation procedure for an $i$-th projection can be written as
\begin{equation}
  \label{eq.scattermodel}
  \widetilde{\mathcal P}_s(\mu)(i) := \frac {I_{\Sigma}}{|\mathit{Src}|}  \texttt{Int}(\texttt{Sample}(\mathrm{Rot}_{\varphi_i}(\mathit{Src}), \widetilde \mu), \widetilde \mu),
\end{equation}
where $\mathrm{Rot}_{\varphi_i}$ denotes the transformation which rotates source photons' initial coordinates and directions to match the X-ray source position with angle $\varphi_i$.

\begin{figure*}[t!]
    \centering
    \subfloat[]{\includegraphics[ width=0.25\linewidth]{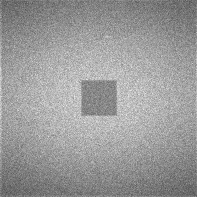}}
    \hfil
    \subfloat[]{\includegraphics[ width=0.25\linewidth]{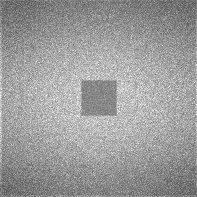}}
    \hfil
    \subfloat[]{\includegraphics[ width=0.25\linewidth]{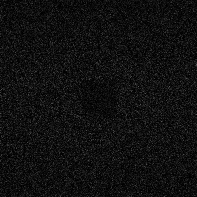}}
    \caption{(a) Phantom projection from G4 (b) Phantom projection from our simulator (c) Absolute error (same display windows)}
    \label{fig:proj-sim}
\end{figure*}

\begin{table*}[t]
\caption{Simulation statistics, mean $\pm$ std.dev.}
\label{tab:sim-stat}
\centering
\begin{tabular}{|c|c c | c c|}
\hline 
  Phantom & \multicolumn{2}{|c|}{Center window} & \multicolumn{2}{|c|}{Corner window} \\
  & Geant4 & Ours & Geant4 & Ours\\
  \hline
Water cube & $3891 \pm 229$ & $3892 \pm 372$ & $2405 \pm 238$ & $2419 \pm 333$\\
Water cube with bone insert & $2645 \pm 223$ & $2652 \pm 206$ & $2356 \pm 273$ & $2343 \pm 314$\\
90\% water, 10\% bone mix & $1901 \pm 199$ & $1927 \pm 261$ & $1192 \pm 178$ & $1190 \pm 221$\\
\hline
\end{tabular}
\end{table*}

\section{Results}
In order to validate our simulator, a C++ test bench using Geant4 \cite{geant4a}, \cite{geant4b}, \cite{geant4c} was created and configured to work with our phase file and a number of simple digital phantoms composed from water and bone materials with various densities. Sample projections for water cube phantom with bone insert in the center are provided in Fig. \ref{fig:proj-sim}. Simulation statistics for different phantoms is provided in Tab \ref{tab:sim-stat} for comparison, where mean and averages are computed in $20 \times 20$ windows positioned in either center or corner of the projections. Photon counts were similar in both simulations, however, Geant4 doesn't rely on explicit integration for scatter computation, resulting in slightly different noise patterns.

The results were obtained using $\mathit{Src}$ phase file subsample containing $64^3$ photons, scatter up to order 10 was modeled explicitly using \eqref{eq.pathint} and the residual scatter contribution was approximated by multiplying the output scatter signal by a factor of $1.02$. In this configuration, it takes simulator around 2.5 seconds to produce a single scatter-corrupted projection on a A100 GPU and around 1.3 seconds on H100 GPU. Furthermore, increasing scatter order up to 30 reduces the disagreement with Geant4 to $<1\%$ for human-sized water and bone phantoms that we tested.

Finally, the simulator has been used to generate scatter-corrupted projections online from augmented CT volumes for training of deep learning reconstruction algorithms in PyTorch.

\bibliographystyle{elsarticle-harv} 
\bibliography{bibliography}

@article{geant4a,
    author = "Agostinelli, S. and others",
    collaboration = "GEANT4",
    title = "{GEANT4 - A Simulation Toolkit}",
    reportNumber = "SLAC-PUB-9350, FERMILAB-PUB-03-339, CERN-IT-2002-003",
    doi = "10.1016/S0168-9002(03)01368-8",
    journal = "Nucl. Instrum. Meth. A",
    volume = "506",
    pages = "250--303",
    year = "2003"
}

@article{geant4b,
title = {Recent developments in Geant4},
journal = {Nuclear Instruments and Methods in Physics Research Section A: Accelerators, Spectrometers, Detectors and Associated Equipment},
volume = {835},
pages = {186-225},
year = {2016},
issn = {0168-9002},
doi = {https://doi.org/10.1016/j.nima.2016.06.125},
url = {https://www.sciencedirect.com/science/article/pii/S0168900216306957},
author = {J. Allison and K. Amako and J. Apostolakis and P. Arce and M. Asai and T. Aso and E. Bagli and A. Bagulya and S. Banerjee and G. Barrand and B.R. Beck and A.G. Bogdanov and D. Brandt and J.M.C. Brown and H. Burkhardt and Ph. Canal and D. Cano-Ott and S. Chauvie and K. Cho and G.A.P. Cirrone and G. Cooperman and M.A. Cortés-Giraldo and G. Cosmo and G. Cuttone and G. Depaola and L. Desorgher and X. Dong and A. Dotti and V.D. Elvira and G. Folger and Z. Francis and A. Galoyan and L. Garnier and M. Gayer and K.L. Genser and V.M. Grichine and S. Guatelli and P. Guèye and P. Gumplinger and A.S. Howard and I. Hřivnáčová and S. Hwang and S. Incerti and A. Ivanchenko and V.N. Ivanchenko and F.W. Jones and S.Y. Jun and P. Kaitaniemi and N. Karakatsanis and M. Karamitros and M. Kelsey and A. Kimura and T. Koi and H. Kurashige and A. Lechner and S.B. Lee and F. Longo and M. Maire and D. Mancusi and A. Mantero and E. Mendoza and B. Morgan and K. Murakami and T. Nikitina and L. Pandola and P. Paprocki and J. Perl and I. Petrović and M.G. Pia and W. Pokorski and J.M. Quesada and M. Raine and M.A. Reis and A. Ribon and A. {Ristić Fira} and F. Romano and G. Russo and G. Santin and T. Sasaki and D. Sawkey and J.I. Shin and I.I. Strakovsky and A. Taborda and S. Tanaka and B. Tomé and T. Toshito and H.N. Tran and P.R. Truscott and L. Urban and V. Uzhinsky and J.M. Verbeke and M. Verderi and B.L. Wendt and H. Wenzel and D.H. Wright and D.M. Wright and T. Yamashita and J. Yarba and H. Yoshida}
}

@ARTICLE{geant4c,
  author={Allison, J. and Amako, K. and Apostolakis, J. and Araujo, H. and Arce Dubois, P. and Asai, M. and Barrand, G. and Capra, R. and Chauvie, S. and Chytracek, R. and Cirrone, G.A.P. and Cooperman, G. and Cosmo, G. and Cuttone, G. and Daquino, G.G. and Donszelmann, M. and Dressel, M. and Folger, G. and Foppiano, F. and Generowicz, J. and Grichine, V. and Guatelli, S. and Gumplinger, P. and Heikkinen, A. and Hrivnacova, I. and Howard, A. and Incerti, S. and Ivanchenko, V. and Johnson, T. and Jones, F. and Koi, T. and Kokoulin, R. and Kossov, M. and Kurashige, H. and Lara, V. and Larsson, S. and Lei, F. and Link, O. and Longo, F. and Maire, M. and Mantero, A. and Mascialino, B. and McLaren, I. and Mendez Lorenzo, P. and Minamimoto, K. and Murakami, K. and Nieminen, P. and Pandola, L. and Parlati, S. and Peralta, L. and Perl, J. and Pfeiffer, A. and Pia, M.G. and Ribon, A. and Rodrigues, P. and Russo, G. and Sadilov, S. and Santin, G. and Sasaki, T. and Smith, D. and Starkov, N. and Tanaka, S. and Tcherniaev, E. and Tome, B. and Trindade, A. and Truscott, P. and Urban, L. and Verderi, M. and Walkden, A. and Wellisch, J.P. and Williams, D.C. and Wright, D. and Yoshida, H.},
  journal={IEEE Transactions on Nuclear Science}, 
  title={Geant4 developments and applications}, 
  year={2006},
  volume={53},
  number={1},
  pages={270-278},
  doi={10.1109/TNS.2006.869826}}

@article{Poludniowski_2009,
doi = {10.1088/0031-9155/54/12/016},
url = {https://dx.doi.org/10.1088/0031-9155/54/12/016},
year = {2009},
month = {jun},
publisher = {},
volume = {54},
number = {12},
pages = {3847},
author = {Poludniowski, G and Evans, P M and Hansen, V N and Webb, S},
title = {An efficient Monte Carlo-based algorithm for scatter correction in keV cone-beam CT},
journal = {Physics in Medicine \& Biology}
}

@article{wang2018,
author = {Wang, Adam and Maslowski, Alexander and Messmer, Philippe and Lehmann, Mathias and Strzelecki, Adam and Yu, Elaine and Paysan, Pascal and Brehm, Marcus and Munro, Peter and Star-Lack, Josh and Seghers, Dieter},
title = {Acuros CTS: A fast, linear Boltzmann transport equation solver for computed tomography scatter – Part II: System modeling, scatter correction, and optimization},
journal = {Medical Physics},
volume = {45},
number = {5},
pages = {1914-1925},
doi = {https://doi.org/10.1002/mp.12849},
url = {https://aapm.onlinelibrary.wiley.com/doi/abs/10.1002/mp.12849},
eprint = {https://aapm.onlinelibrary.wiley.com/doi/pdf/10.1002/mp.12849},
year = {2018}
}

@article{xraylib2011,
title = {The xraylib library for X-ray–matter interactions. Recent developments},
journal = {Spectrochimica Acta Part B: Atomic Spectroscopy},
volume = {66},
number = {11},
pages = {776-784},
year = {2011},
issn = {0584-8547},
doi = {https://doi.org/10.1016/j.sab.2011.09.011},
url = {https://www.sciencedirect.com/science/article/pii/S0584854711001984},
author = {Tom Schoonjans and Antonio Brunetti and Bruno Golosio and Manuel {Sanchez del Rio} and Vicente Armando Solé and Claudio Ferrero and Laszlo Vincze}
}

@book{halmos1974,
	author = {Paul R. Halmos},
	editor = {},
	publisher = {Springer Verlag},
	title = {Measure Theory},
	year = {1974}
}

@article{lin21,
author = {Guiyuan Lin and Shiwo Deng and Xiaoqun Wang},
journal = {Opt. Express},
number = {9},
pages = {13746--13763},
publisher = {Optica Publishing Group},
title = {Quasi-Monte Carlo method for calculating X-ray scatter in CT},
volume = {29},
month = {Apr},
year = {2021},
url = {https://opg.optica.org/oe/abstract.cfm?URI=oe-29-9-13746},
doi = {10.1364/OE.422534},
}

@article{letourneau2005,
title={Cone-beam-CT guided radiation therapy: technical implementation},
author={Létourneau, D and Wong, J W and Oldham, M and Gulam, M and Watt, L and Jaffray, D A and Siewerdsen, J H and Martinez, A A},
year={2005},
journal={Radiother Oncol},
volume={75},
number={3},
pages={279-286},
doi={doi:10.1016/j.radonc.2005.03.001}
}

\end{document}